\documentclass[11pt]{article}
\usepackage[margin=1in]{geometry}
\usepackage{amsmath,amssymb,amsthm}
\usepackage{tikz}
\usepackage[noadjust]{cite}
\usepackage[hidelinks]{hyperref}
\usepackage[capitalise,noabbrev]{cleveref}
\usepackage{enumitem}
\newtheorem{theorem}{Theorem}
\newtheorem{lemma}{Lemma}
\newtheorem{corollary}[theorem]{Corollary}
\newtheorem{observation}{Observation}
\crefname{observation}{Observation}{Observations}

\crefname{claim}{Claim}{Claims}
\newtheorem{statement}{Statement}
\crefname{statement}{Statement}{Statements}

\newcommand{\problem}[1]{{\upshape\textsc{#1}}}

\newcommand{\uedge}[2]{\{#1,#2\}}
\newcommand{\avtx}[2]{a_{#1}^{#2}}
\newcommand{\bvtx}[2]{b_{#1}^{#2}}
\newcommand{\colorset}{[3]}
\newcommand{\treedepth}[1]{\operatorname{dep}(#1)}

\theoremstyle{definition}
\newtheorem{treeproblem}[theorem]{Problem}

\definecolor{purple}{HTML}{1A1AB3}
\definecolor{red}{HTML}{D32F2F}
\definecolor{green}{HTML}{2E7D32}

\DeclareEmphSequence{\color{purple}\itshape}

\AtBeginEnvironment{algorithm}{%
  \DeclareEmphSequence{\itshape}
}
\AtEndEnvironment{algorithm}{%
  \DeclareEmphSequence{\color{purple}\itshape}
}

\AtBeginEnvironment{thebibliography}{%
  \DeclareEmphSequence{\itshape}
}
\AtEndEnvironment{thebibliography}{%
  \DeclareEmphSequence{\color{purple}\itshape}
}

\hypersetup{
  colorlinks=true,
  linkcolor=red,
  citecolor=green
}

\let\phi\varphi
\title{Detecting Tree $3$-Spanners Is \(\mathrm{NP}\)-complete}
\author{Tzu-Ching Chan, Peng-Ting Lin, Yu-Sheng Shih, Meng-Tsung Tsai, Ting-An Wu \medskip\\
  Institute of Information Science, Academia Sinica \medskip\\
  \texttt{\{chantzuching,ptlin,mttsai,ericwu\}@iis.sinica.edu.tw}}
\date{}

\begin{document}
\maketitle
\begin{abstract}
A $t$-spanner of a simple undirected graph $G$ is a spanning subgraph $H$ of $G$ such that, for each edge $\{u,v\}$ in $G$, there is a path in $H$ from $u$ to $v$ consisting of at most $t$ edges. Awerbuch (1985) uses this notion for network synchronization, and Peleg and Sch\"{a}ffer (1989) formalize it by defining $t$-spanners. A tree $t$-spanner is a $t$-spanner that is a tree.

\medskip

For each integer parameter $t$, the tree $t$-spanner detection problem takes a simple undirected graph $G$ as input and outputs ``yes'' if $G$ has a tree $t$-spanner and ``no'' otherwise. Cai and Corneil (1995) show that the tree $t$-spanner detection problem is in $\mathrm{P}$ if $t=1$ or $t=2$ and is NP-complete if $t\ge 4$. They leave the case $t=3$ open. In this paper, we prove that this remaining case is NP-complete under logspace many-to-one reductions, even on graphs of diameter at most~\(4\).
Together with the polynomial-time algorithm of Papoutsakis~(2014) for graphs of diameter
at most~\(3\), this result yields a dichotomy in terms of the diameter bound.
\end{abstract}
\section{Introduction}
\label{sec:intro}

Peleg and Sch\"{a}ffer~\cite{PelegS89} define a \emph{$t$-spanner} of a simple
undirected graph $G$ as a spanning subgraph $H$ such that, for each edge
$\uedge{u}{v}$ in $G$, there is a path in $H$ from $u$ to $v$ consisting of
at most $t$ edges. The notion of a spanner is implicit in Awerbuch's work
on network synchronization~\cite{Awerbuch85}.
A \emph{tree $t$-spanner} is a $t$-spanner that is a tree. Both notions extend to weighted graphs~\cite{AlthoferDDJS93,Cai95}, but we consider only unweighted graphs.
For each integer parameter $t$, the tree $t$-spanner detection problem takes a simple undirected graph $G$ as input and outputs ``yes'' if $G$ has a tree $t$-spanner and ``no'' otherwise.
Cai and Corneil~\cite{Cai95} show that detecting a tree $t$-spanner is in \(\mathrm{P}\) if $t=1$ or $t=2$ and is \(\mathrm{NP}\)-complete if $t\ge 4$, leaving the time complexity of detecting a tree $3$-spanner open. The open status of this problem has been reiterated in several subsequent works~\cite{Brandstadt04,PandaDas09,Papoutsakis18,Couto20,Couto25,Couto26}.
Formally, we define:
\begin{treeproblem}[\problem{Tree \(t\)-Spanner}]
\label{prob:tree-spanner}
~
\begin{itemize}
  \item \textbf{Input:} An $n$-vertex simple undirected graph $G=(V,E)$.
  \item \textbf{Parameter:} An integer $t$.
  \item \textbf{Question:} Does $G$ contain a $t$-spanner that is a spanning tree?
\end{itemize}
\end{treeproblem}

Our main theorem is:

\begin{theorem}\label{thm:main}
\problem{Tree \(3\)-Spanner} is \(\mathrm{NP}\)-complete under logspace many-to-one reductions.
\end{theorem}

We note that \cref{thm:main} holds even when the input graph is required to have diameter at most~\(4\).
On the other hand, Papoutsakis~\cite[Theorem~2]{Papoutsakis14} shows that
\problem{Tree \(3\)-Spanner} is in \(\mathrm{P}\) on graphs of diameter at most~\(3\).
Together, these results give the following dichotomy.

\begin{corollary}\label{cor:diameter}
For each integer $d\ge 1$, \problem{Tree \(3\)-Spanner} on graphs
of diameter at most $d$ is in $\mathrm{P}$ if $d\le 3$ and is
\(\mathrm{NP}\)-complete under logspace many-to-one reductions if $d\ge 4$.
\end{corollary}

In a 2025 preprint, Lin and Lin~\cite{lin2025} propose a polynomial-time algorithm for detecting tree $3$-spanners. In 2026, both Couto et al.~\cite{Couto26} and de Berg et al.~\cite{DeBerg26} still list the complexity of this problem as open. We notice a gap between what Lin and Lin state in Lemma~4.3 and what their proof establishes, and give a counterexample to the lemma as stated.

\paragraph{Paper Organization.}
In \cref{sec:prel}, we introduce our notation.
In \cref{sec:reduction}, we present the reduction from \problem{3-Coloring} and establish the diameter dichotomy.
In \cref{sec:counterexample}, we give a counterexample to Lin and Lin's Lemma~4.3~\cite{lin2025} as stated.
\section{Preliminaries}
\label{sec:prel}

For a graph \(G\), let \(V(G)\) (resp. \(E(G)\)) denote the vertex set (resp. edge set) of $G$. Let \(N_G(x)\) denote the set of vertices adjacent to \(x\) in \(G\) and \(d_G(x,y)\) denote the number of edges on a shortest path in $G$ from \(x\) to \(y\). For \(X\subseteq V(G)\), let \(G[X]\) denote the subgraph of \(G\) induced by \(X\). Let \(G-v\) denote the graph obtained from \(G\) by deleting \(v\) and all its incident edges. We denote a path with vertices \(v_0,v_1,\ldots,v_\ell\) in this order by \(v_0\text{-}v_1\text{-}\cdots\text{-}v_\ell\).

In an undirected tree \(T\) rooted at \(r\), the depth of a vertex \(v\) is
\(\treedepth{v}=d_T(r,v)\). We root each component of \(T-r\)
at its unique vertex adjacent to \(r\) in \(T\).
If \(u\) and \(v\) lie in different components of \(T-r\), then
\(d_T(u,v)=\treedepth{u}+\treedepth{v}\).

For every positive integer \(k\), let \([k]=\{1,\ldots, k\}\). A \emph{proper \(3\)-coloring} of \(G\) is a map \(\phi\colon V(G)\to\colorset\) such that \(\phi(x)\ne \phi(y)\) for every edge \(\uedge{x}{y}\in E(G)\). If $G$ admits a proper 3-coloring, then we say that $G$ is \emph{3-colorable}. The \problem{3-Coloring} problem asks whether a given graph \(G\) is 3-colorable. Our reduction relies on the following result.

\begin{theorem}[{\cite[Theorem~9.8]{Papadimitriou94}}]
\label{thm:3coloring}
\problem{3-Coloring} is \(\mathrm{NP}\)-complete under logspace many-to-one reductions.
\end{theorem}
\section{The reduction}
\label{sec:reduction}
We prove \cref{thm:main} by a logspace many-to-one reduction from \problem{3-Coloring}. Given an undirected graph \(G\), we construct an undirected graph \(H\) such that \(G\) is \(3\)-colorable if and only if \(H\) admits a tree \(3\)-spanner.

\subsection{Construction of the auxiliary graph \texorpdfstring{\(H\)}{H}}
\label{sec:construction}
\suppressfloats[t]

For every vertex \(x\in V(G)\), we add a subgraph \(M_x\) to \(H\). We call \(M_x\) the \emph{vertex gadget} for $x$, constructed as follows. Let
\[
 A_x=\{\avtx{1}{x},\avtx{2}{x},\avtx{3}{x}\},\qquad
 B_x=\{\bvtx{1}{x},\bvtx{2}{x},\bvtx{3}{x}\}.
\]
We start with a copy of \(K_6\) on the vertex set \(A_x\cup B_x\). For each \(i\in[3]\), we replace the edge \(\uedge{\avtx{i}{x}}{\bvtx{i}{x}}\) with the path \(\avtx{i}{x}\text{-}x_i\text{-}\bvtx{i}{x}\), where \(x_i\) is a new vertex. When discussing $M_x$, we abbreviate $\avtx{i}{x}$ (resp. $\bvtx{i}{x}$)  to $a_i$ (resp. $b_i$), whenever the context is clear.

\begin{figure}[t]
  \centering
\begin{tikzpicture}[
  line cap=round, line join=round,
  vertex/.style={circle, inner sep=0pt, minimum size=4.5pt},
  port/.style={vertex, draw=black!85, fill=white, line width=.65pt},
  vertex label/.style={font=\small, inner sep=1pt},
  gadget edge/.style={draw=black!35, line width=.5pt},
  root edge/.style={draw=rootblue, line width=.62pt},
  matching edge/.style={draw=black, line width=1.15pt}
]
  \definecolor{gadgetA}{HTML}{2864AF}
  \definecolor{gadgetB}{HTML}{B47135}
  \definecolor{rootblue}{HTML}{447097}
  \begin{scope}[shift={(-8.28,.10)},scale=1.24]
    \foreach \i/\theta in {1/0,2/120,3/240}{
      \coordinate (ma\i) at ({\theta+30}:1.53);
      \coordinate (mb\i) at ({\theta-30}:1.53);
      \coordinate (mp\i) at (\theta:{1.53*cos(30)});
    }
    \draw[gadget edge] (ma1)--(ma2)--(ma3)--cycle
                       (mb1)--(mb2)--(mb3)--cycle;
    \foreach \i in {1,2,3}{
      \foreach \j in {1,2,3}{
        \ifnum\i=\j\relax\else
          \draw[gadget edge] (ma\i)--(mb\j);
        \fi
      }
      \draw[matching edge] (ma\i)--(mp\i)--(mb\i);
    }
    \foreach \i/\theta in {1/0,2/120,3/240}{
      \node[vertex, fill=gadgetA] at (ma\i) {};
      \node[vertex, fill=gadgetB] at (mb\i) {};
      \node[port] at (mp\i) {};
      \node[vertex label] at ({\theta+30}:1.93) {$a_{\i}$};
      \node[vertex label] at ({\theta-30}:1.93) {$b_{\i}$};
      \node[vertex label] at (\theta:1.68) {$x_{\i}$};
    }
  \end{scope}

  \begin{scope}[scale=1.25]
    \coordinate (r) at (0,1.79);

    \foreach \v/\side in {x/1,y/-1}{
      \begin{scope}[xscale=\side, xshift=-2.22cm]
        \foreach \i/\theta in {1/0,2/120,3/240}{
          \coordinate (\v a\i) at ({\theta+30}:1.38);
          \coordinate (\v b\i) at ({\theta-30}:1.38);
          \coordinate (\v p\i) at (\theta:{1.38*cos(30)});
        }
      \end{scope}
      \draw[gadget edge] (\v a1)--(\v p1)--(\v b1)--(\v a3)
        --(\v p3)--(\v b3)--(\v a2)--(\v p2)--(\v b2)--cycle;
    }

    \foreach \v/\side in {x/1,y/-1}{
      \foreach \i in {1,2,3}{
        \draw[root edge] (r)--(\v a\i);
      }
      \draw[root edge] (r)--(\v p1) (r)--(\v p2);
      \begin{scope}[xscale=\side]
        \draw[root edge] (r) .. controls (-.83,1.27) and (-2.08,-.05) .. (\v p3);
      \end{scope}
    }
    \draw[matching edge] (xp1)--(yp1);
    \draw[matching edge] (xp2) .. controls (-2.75,2.83) and (2.75,2.83) .. (yp2);
    \draw[matching edge] (xp3) .. controls (-2.75,-2.54) and (2.75,-2.54) .. (yp3);

    \foreach \v/\side in {x/1,y/-1}{
      \foreach \i in {1,2,3}{
        \node[vertex, fill=gadgetA] at (\v a\i) {};
        \node[vertex, fill=gadgetB] at (\v b\i) {};
        \node[port] at (\v p\i) {};
      }
      \begin{scope}[xscale=\side]
        \node[vertex label] at (-1.29,.39) {$a_1^\v$};
        \node[vertex label] at (-3.75,.82) {$a_2^\v$};
        \node[vertex label] at (-1.90,-1.58) {$a_3^\v$};
        \node[vertex label] at (-.71,-.73) {$b_1^\v$};
        \node[vertex label] at (-2.06,1.73) {$b_2^\v$};
        \node[vertex label] at (-3.75,-.82) {$b_3^\v$};
        \node[vertex label] at (-.70,-.22) {$\v_1$};
        \node[vertex label] at (-3.10,1.27) {$\v_2$};
        \node[vertex label] at (-3.14,-1.28) {$\v_3$};
        \node at (-2.48,.03) {$M_\v$};
      \end{scope}
    }
    \node[vertex, fill=black] at (r) {};
    \node[vertex label, above=5pt] at (r) {$r$};
  \end{scope}
  \node[vertex label] at (-8.28,-3.12) {(a) Gadget $M_x$.};
  \node[vertex label] at (0,-3.12) {(b) An illustration of $H$ for $G=K_2$.};
\end{tikzpicture}
  \caption{Construction of \(H\) when \(G\) consists of a single edge \(\uedge{x}{y}\). In (b), some edges within \(M_x\) and \(M_y\) are omitted for clarity.}
  \label{fig:construction}
\end{figure}
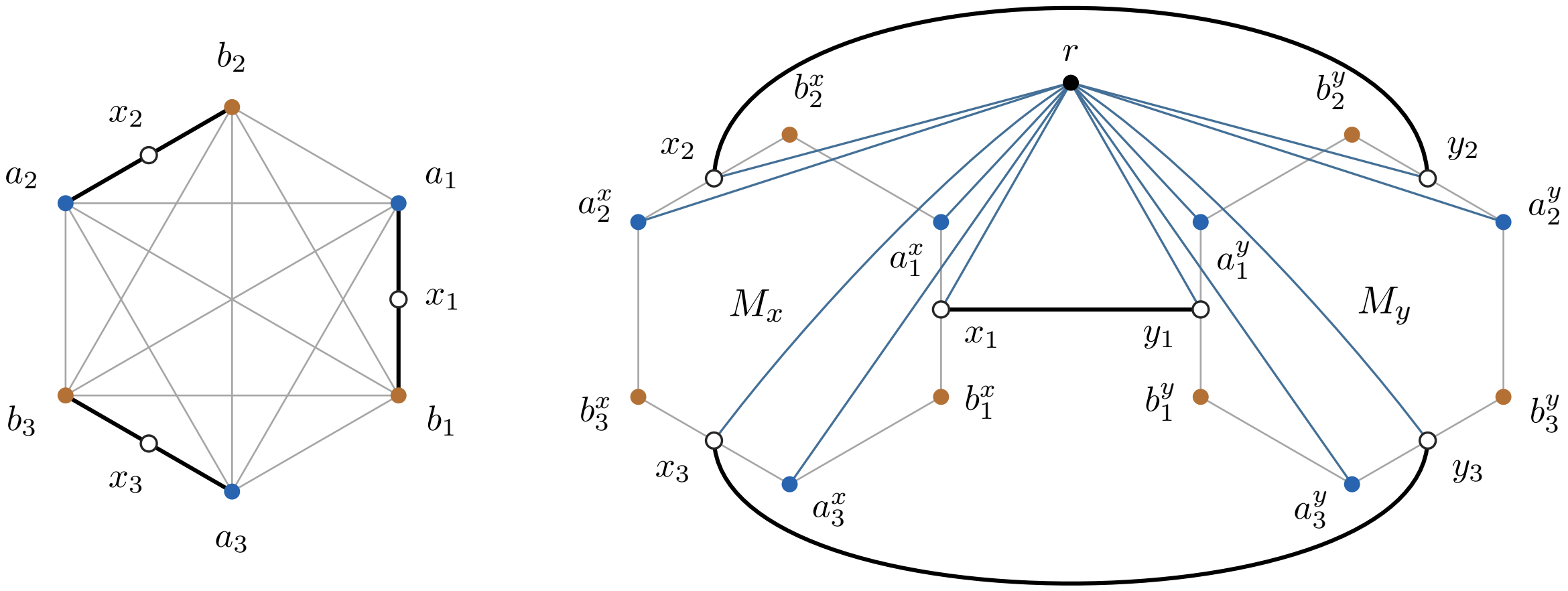

For each edge \(\uedge{x}{y}\in E(G)\), we join \(x_i\) to \(y_i\) for every \(i\in[3]\). Finally, we add a new vertex $r$ to $H$ and, for each gadget $M_x$, add an edge from $r$ to each vertex in $\{x_1,x_2,x_3\}\cup A_x$. Figure~\ref{fig:construction} illustrates the construction.

\vspace{0pt minus 6pt}
\subsection{From a proper 3-coloring to a tree 3-spanner}\label{sec:color_to_spanner}
\begin{figure}[!t]
  \centering
  \input{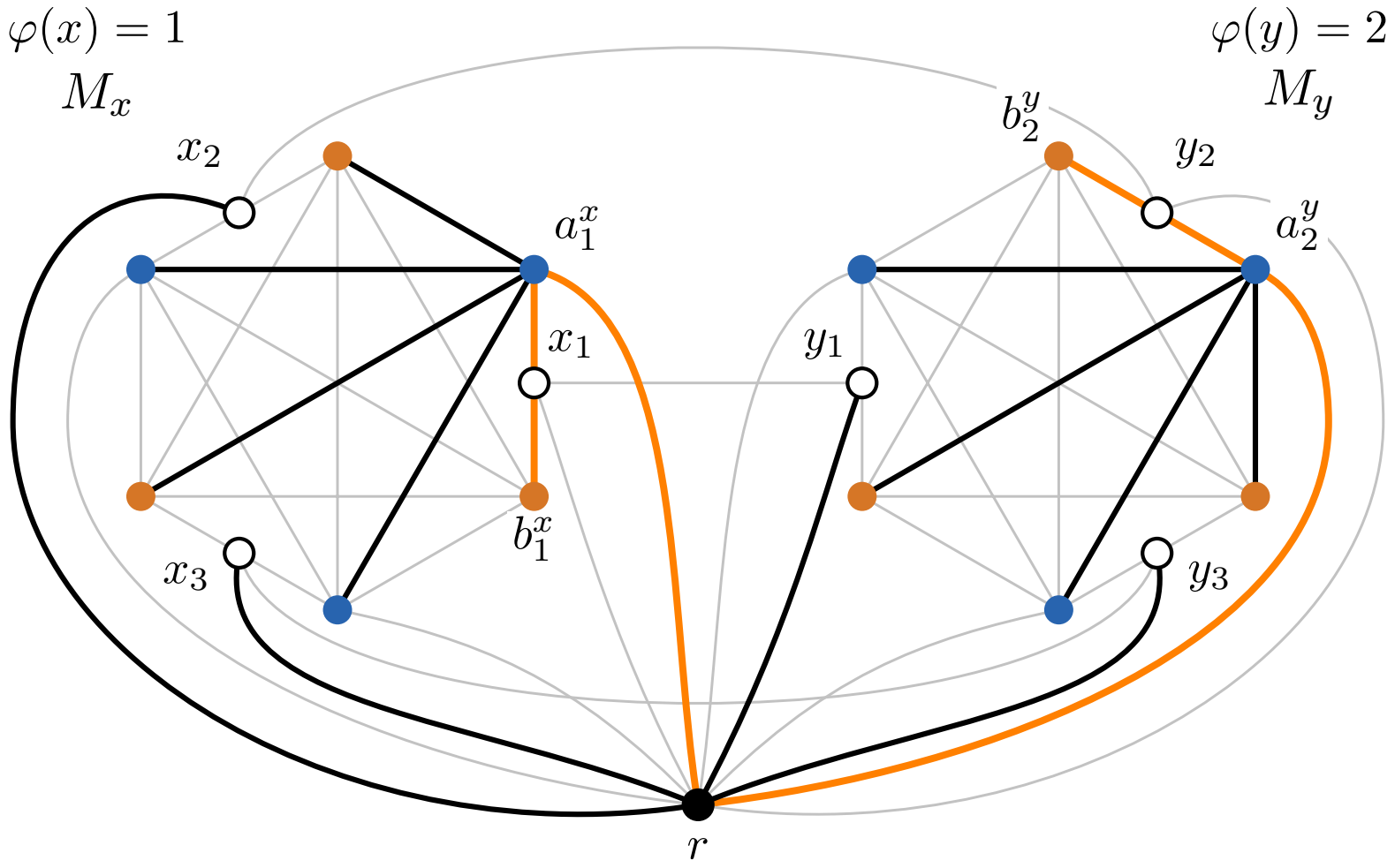}
  \caption{The tree $3$-spanner $T$ of the graph $H$ in Figure~\ref{fig:construction}(b) for $\phi(x)=1$ and $\phi(y)=2$. The tree $T$ consists of the orange and black edges. The orange paths are $r\text{-}\avtx{1}{x}\text{-}x_1\text{-}\bvtx{1}{x}$ and $r\text{-}\avtx{2}{y}\text{-}y_2\text{-}\bvtx{2}{y}$. The gray edges do not belong to $T$.}
  \label{fig:color_to_spanner}
\end{figure}

Suppose \(G\) has a proper \(3\)-coloring \(\phi\colon V(G)\to\colorset\). We construct a tree \(3\)-spanner \(T\) of \(H\) rooted at \(r\) by making the following edge choices for each gadget \(M_x\). Set \(i=\phi(x)\) and include all edges of the path \(r\text{-}a_i\text{-}x_i\text{-}b_i\) in $T$. For each \(j\in\colorset\setminus\{i\}\), include the edges \(\uedge{r}{x_j}\), \(\uedge{a_i}{a_j}\), and \(\uedge{a_i}{b_j}\) in $T$. For each \(x\in V(G)\), the nine edges selected for \(M_x\) form a spanning tree $T_x$ on the vertex set \(V(M_x)\cup\{r\}\). Since these trees $T_x$ for $x \in V(G)$ share only the vertex \(r\), their union is a spanning tree of \(H\). \Cref{fig:color_to_spanner} shows the resulting tree \(3\)-spanner \(T\) for the example in Figure~\ref{fig:construction}(b), where the orange and black edges form \(T\).

To show that \(T\) is a tree \(3\)-spanner of \(H\), it suffices to check that \(d_T(u,v)\le 3\) for every edge \(\uedge{u}{v}\in E(H)\). Depending on the endpoints of \(\uedge{u}{v}\), we consider the following three cases:

\par\smallskip
\noindent\textbf{Edges within a vertex gadget.} For each gadget \(M_x\), let \(i=\phi(x)\). In \(T\), every vertex of \(M_x\) is at distance at most one from \(a_i\), except for \(b_i\) and the two vertices \(x_j\) with \(j\ne i\), which are at distance two. No edge of \(H\) joins two of these three vertices. Thus, for every edge \(\uedge{u}{v}\) in \(M_x\), we have \(d_T(u,v)\le d_T(u,a_i)+d_T(a_i,v)\le 1+2\).

\par\smallskip
\noindent\textbf{Edges incident to \(r\).} In \(H\), the neighbors of \(r\) in each gadget \(M_x\) are the vertices of \(A_x\) and the three vertices \(x_1,x_2,x_3\). Let \(i=\phi(x)\). In \(T\), each of these vertices is a child of either \(r\) or \(a_i\). Since \(a_i\) is a child of \(r\), each neighbor of $r$ has depth at most two.

\par\smallskip
\noindent\textbf{Edges between vertex gadgets.} Consider an edge \(\uedge{x_i}{y_i}\) for $i \in [3]$ joining two gadgets \(M_x\) and \(M_y\). In \(T\), the vertex \(x_i\) has depth two if \(i = \phi(x)\) and depth one otherwise ($i \ne \phi(x)$). The same holds for \(y_i\) with \(\phi(y)\) in place of \(\phi(x)\). Since \(\uedge{x}{y}\in E(G)\), we have \(\phi(x)\ne \phi(y)\), so at most one of $x_i$ and $y_i$ has depth two. Thus, the path in $T$ between \(x_i\) and \(y_i\)  passes through \(r\) and has length at most three.\par

\subsection{From a tree 3-spanner to a proper 3-coloring}\label{sec:soundness} 
Suppose \(H\) admits a tree \(3\)-spanner \(T\). The following lemma shows how to obtain a proper \(3\)-coloring of \(G\) from \(T\).

\begin{lemma}\label{clm:root}
Let \(H\) be the graph constructed from \(G\) in \cref{sec:construction}, and let \(T\) be a tree \(3\)-spanner of \(H\) rooted at \(r\). The following three properties hold.
\begin{enumerate}[label=(\Roman*),ref=\Roman*]
    \item\label{item:1} For each \(x\in V(G)\), the three vertices of \(B_x\) lie in a single component of \(T-r\).
    \item\label{item:2} For each \(x\in V(G)\), let \(q_x\) be the unique vertex in the component in \labelcref{item:1} adjacent to \(r\) in \(T\). Then \(q_x\in A_x\).
    \item\label{item:3} Using \(q_x\) from \labelcref{item:2}, define a map \(\phi\colon V(G)\to[3]\) by setting \(\phi(x)=i\) if \(q_x=\avtx{i}{x}\). Then \(\phi\) is a proper \(3\)-coloring of \(G\).
\end{enumerate}
\end{lemma}

We now use \cref{clm:root} to complete the proof of \cref{thm:main}.

\begin{proof}[Proof of \cref{thm:main}]
By \cref{sec:color_to_spanner} and \labelcref{item:3} of \cref{clm:root}, \(G\) is \(3\)-colorable if and only if \(H\) admits a tree \(3\)-spanner. It remains to show that the reduction can be carried out in logarithmic space. We construct the adjacency matrix of \(H\) one entry at a time. For any two distinct vertices \(x,y\in V(G)\), the edges between \(M_x\) and \(M_y\) are determined by whether \(\uedge{x}{y}\in E(G)\). All other entries are determined solely by the corresponding vertex labels. Storing the current pair of vertex labels and the counters needed to scan the input requires only \(O(\log |V(G)|)\) bits of workspace. Since \problem{3-Coloring} is \(\mathrm{NP}\)-complete under logspace many-to-one reductions (\cref{thm:3coloring}), \problem{Tree \(3\)-Spanner} also is \(\mathrm{NP}\)-hard under such reductions.

For membership in \(\mathrm{NP}\), let \(H\) be an arbitrary input graph. We can check in polynomial time that a proposed solution $T$ is a spanning tree of \(H\) and that \(d_T(u,v)\le 3\) for every \(\uedge{u}{v}\in E(H)\).
\end{proof}

To prove \cref{clm:root}, we need the following observation, which gives a sufficient condition for two adjacent vertices of \(H\) to lie in the same component of \(T-r\).

\begin{observation}\label{obs:component}
Let \(\uedge{u}{v}\in E(H)\) with \(u,v\ne r\). If \(\treedepth{u}+\treedepth{v}\ge 4\), then \(u\) and \(v\) lie in the same component of \(T-r\).
\end{observation}
\begin{proof}
Suppose that \(u\) and \(v\) lie in different components of \(T-r\). Then the unique path from \(u\) to \(v\) in \(T\) passes through \(r\). Hence
\[
d_T(u,v)=d_T(u,r)+d_T(r,v)=\treedepth{u}+\treedepth{v}\ge 4.
\]
On the other hand, since \(\uedge{u}{v}\in E(H)\) and \(T\) is a tree \(3\)-spanner of \(H\), we have \(d_T(u,v)\le 3\), a contradiction.
\end{proof}

\begin{proof}[Proof of \cref{clm:root}]
We prove \labelcref{item:1}, \labelcref{item:2}, and \labelcref{item:3} in turn.

\medskip
\noindent\textbf{Proof of \labelcref{item:1}.}
For each gadget \(M_x\), the three vertices of \(B_x\) form a triangle in \(H\). None is adjacent to \(r\) in \(H\), so \(\treedepth{b_i}\ge 2\) for every \(i\in[3]\). By \cref{obs:component}, all three vertices lie in the same component of \(T-r\).

\medskip
\noindent\textbf{Proof of \labelcref{item:2}.}
We begin with showing that for every \(x\in V(G)\) and \(j\in[3]\), the distance from \(q_x\) to \(x_j\) in \(H-r\) is at most two. For every $j \in [3]$, since \(\uedge{r}{x_j}\in E(H)\), we have \(\treedepth{x_j}\le 3\). 

If \(x_j\) lies in the component of \(T-r\) rooted at \(q_x\), then the path from \(r\) to \(x_j\) in \(T\) starts with the edge \(\uedge{r}{q_x}\). Removing this edge leaves a path from \(q_x\) to \(x_j\) of length at most two in \(H-r\).

Otherwise, since \(\uedge{b_j}{x_j}\in E(H)\) and \(b_j,q_x\) lie in the same component of \(T-r\), \cref{obs:component} implies that \(\treedepth{b_j}+\treedepth{x_j}\le 3\). As \(\treedepth{b_j}\ge 2\) and \(\treedepth{x_j}\ge 1\), we have \(\treedepth{b_j}=2\). Thus \(b_j\) is a child of \(q_x\), and \(q_x\text{-}b_j\text{-}x_j\) is a path of length two in \(H-r\).

We now show that \(q_x\in A_x\). By construction, every vertex outside \(A_x\cup B_x\) at distance at most two from \(x_j\) in \(H-r\) is of the form \(y_j\), \(\avtx{j}{y}\), or \(\bvtx{j}{y}\) for some \(y\in V(G)\). Since \(q_x\) is at distance at most two from both \(x_1\) and \(x_2\) in \(H-r\), it follows that \(q_x\in A_x\cup B_x\). As \(q_x\) is adjacent to \(r\), we conclude that \(q_x\in A_x\).

\medskip
\noindent\textbf{Proof of \labelcref{item:3}.}
Suppose, for a contradiction, that \(\phi(x)=\phi(y)=i\) for some edge \(\uedge{x}{y}\in E(G)\). By construction, \(\uedge{x_i}{y_i}\in E(H)\).

Consider the gadget \(M_x\). By \labelcref{item:1}, \labelcref{item:2}, and the definition of \(\phi\), the vertices of \(B_x\) lie in the component of \(T-r\) rooted at \(a_i\). As \(\uedge{a_i}{b_i}\notin E(H)\), \(b_i\) cannot be a child of \(a_i\), so \(\treedepth{b_i}\ge 3\). By \cref{obs:component} applied to \(\uedge{b_i}{x_i}\), \(x_i\) lies in the same component as \(b_i\). Since \(x_i\ne a_i\), we have \(\treedepth{x_i}\ge 2\).

The same argument applies to \(M_y\). Thus \(x_i\) and \(y_i\) both have depth at least two and lie in distinct components of \(T-r\) rooted at \(\avtx{i}{x}\) and \(\avtx{i}{y}\), respectively, contradicting \cref{obs:component}.
\end{proof}
\subsection{The diameter dichotomy}\label{sec:diameters}

\begin{proof}[Proof of \cref{cor:diameter}]
By construction, every vertex of \(H\) is within distance two of \(r\), so \(H\) has diameter at most~\(4\). Hence, for each \(d\ge 4\), the same reduction establishes \(\mathrm{NP}\)-hardness under logspace many-to-one reductions on graphs of diameter at most \(d\). We can also check the diameter bound in polynomial time, so the restricted problem is in \(\mathrm{NP}\). For \(d\le 3\), the result follows from Papoutsakis~\cite[Theorem~2]{Papoutsakis14}.
\end{proof}
\section{A counterexample to Lemma~4.3 of~\texorpdfstring{\cite{lin2025}}{Lin and Lin}}
\label{sec:counterexample}

We give a counterexample to the following statement, which is adapted from the forward implication of Lemma~4.3 of~\cite{lin2025}.

\begin{statement}\label{stmt:counter}
Let \(G\) be a simple undirected graph and let \(X=N_G(v)\cup\{v\}\) for some \(v\in V(G)\). Suppose that \(G-X\) has \(k\ge 2\) connected components \(C_1,\ldots,C_k\), and let \(G_i=G[X\cup V(C_i)]\) for each \(i\in[k]\). If \(G\) admits a tree \(3\)-spanner, then there exist tree \(3\)-spanners \(T_1,\ldots,T_k\) of \(G_1,\ldots,G_k\), respectively, such that \(T_i[X]=T_j[X]\) for all \(i,j\in[k]\).
\end{statement}

In the original formulation, Lin and Lin~\cite{lin2025} further require each \(T_i\) to be a tree \(t\)-spanner of \(G_i\) for the smallest positive integer \(t\) for which \(G_i\) admits one. We show that the conclusion fails even without this additional requirement.

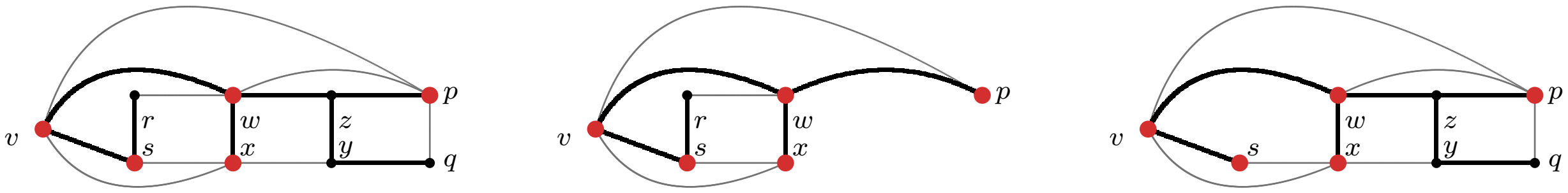
\begin{figure}[!ht]
\centering
\setlength{\unitlength}{1pt}
\begin{picture}(144,68)(0,0)
{\color{black!55}\linethickness{0.45pt}%
\qbezier(11,27)(26,-1)(67,17)
\qbezier(11,27)(30,94)(125,37)
\qbezier(67,37)(97,52)(125,37)
\qbezier(38,37)(52.5,37)(67,37)
\qbezier(38,17)(52.5,17)(67,17)
\qbezier(67,17)(81.5,17)(96,17)
\qbezier(125,37)(125,27)(125,17)
}%
{\linethickness{1.3pt}%
\qbezier(11,27)(26,56)(67,37)
\qbezier(11,27)(24.5,22)(38,17)
\qbezier(38,37)(38,27)(38,17)
\qbezier(67,37)(67,27)(67,17)
\qbezier(67,37)(81.5,37)(96,37)
\qbezier(96,37)(96,27)(96,17)
\qbezier(96,37)(110.5,37)(125,37)
\qbezier(96,17)(110.5,17)(125,17)
}%
\put(11,27){\color{red}\circle*{4.5}}\put(4,24){\makebox(0,0)[r]{\scriptsize $v$}}
\put(38,37){\circle*{2.8}}\put(40,29){\makebox(0,0)[l]{\scriptsize $r$}}
\put(38,17){\color{red}\circle*{4.5}}\put(40,21){\makebox(0,0)[l]{\scriptsize $s$}}
\put(67,37){\color{red}\circle*{4.5}}\put(69,29){\makebox(0,0)[l]{\scriptsize $w$}}
\put(67,17){\color{red}\circle*{4.5}}\put(69,21){\makebox(0,0)[l]{\scriptsize $x$}}
\put(96,37){\circle*{2.8}}\put(98,29){\makebox(0,0)[l]{\scriptsize $z$}}
\put(96,17){\circle*{2.8}}\put(98,21){\makebox(0,0)[l]{\scriptsize $y$}}
\put(125,37){\color{red}\circle*{4.5}}\put(129,37){\makebox(0,0)[l]{\scriptsize $p$}}
\put(125,17){\circle*{2.8}}\put(129,17){\makebox(0,0)[l]{\scriptsize $q$}}
\put(72,2){\makebox(0,0){\small (a) $G$}}
\end{picture}\hfill%
\begin{picture}(144,68)(0,0)
{\color{black!55}\linethickness{0.45pt}%
\qbezier(11,27)(26,-1)(67,17)
\qbezier(11,27)(30,94)(125,37)
\qbezier(38,37)(52.5,37)(67,37)
\qbezier(38,17)(52.5,17)(67,17)
}%
{\linethickness{1.3pt}%
\qbezier(11,27)(24.5,22)(38,17)
\qbezier(38,37)(38,27)(38,17)
\qbezier(11,27)(26,56)(67,37)
\qbezier(67,37)(67,27)(67,17)
\qbezier(67,37)(97,52)(125,37)
}%
\put(11,27){\color{red}\circle*{4.5}}\put(4,24){\makebox(0,0)[r]{\scriptsize $v$}}
\put(38,37){\circle*{2.8}}\put(40,29){\makebox(0,0)[l]{\scriptsize $r$}}
\put(38,17){\color{red}\circle*{4.5}}\put(40,21){\makebox(0,0)[l]{\scriptsize $s$}}
\put(67,37){\color{red}\circle*{4.5}}\put(69,29){\makebox(0,0)[l]{\scriptsize $w$}}
\put(67,17){\color{red}\circle*{4.5}}\put(69,21){\makebox(0,0)[l]{\scriptsize $x$}}
\put(125,37){\color{red}\circle*{4.5}}\put(129,37){\makebox(0,0)[l]{\scriptsize $p$}}
\put(72,2){\makebox(0,0){\small (b) $G_1$}}
\end{picture}\hfill%
\begin{picture}(144,68)(0,0)
{\color{black!55}\linethickness{0.45pt}%
\qbezier(11,27)(26,-1)(67,17)
\qbezier(11,27)(30,94)(125,37)
\qbezier(67,37)(97,52)(125,37)
\qbezier(38,17)(52.5,17)(67,17)
\qbezier(67,17)(81.5,17)(96,17)
\qbezier(125,37)(125,27)(125,17)
}%
{\linethickness{1.3pt}%
\qbezier(11,27)(26,56)(67,37)
\qbezier(11,27)(24.5,22)(38,17)
\qbezier(67,37)(67,27)(67,17)
\qbezier(67,37)(81.5,37)(96,37)
\qbezier(96,37)(96,27)(96,17)
\qbezier(96,37)(110.5,37)(125,37)
\qbezier(96,17)(110.5,17)(125,17)
}%
\put(11,27){\color{red}\circle*{4.5}}\put(4,24){\makebox(0,0)[r]{\scriptsize $v$}}
\put(38,17){\color{red}\circle*{4.5}}\put(40,21){\makebox(0,0)[l]{\scriptsize $s$}}
\put(67,37){\color{red}\circle*{4.5}}\put(69,29){\makebox(0,0)[l]{\scriptsize $w$}}
\put(67,17){\color{red}\circle*{4.5}}\put(69,21){\makebox(0,0)[l]{\scriptsize $x$}}
\put(96,37){\circle*{2.8}}\put(98,29){\makebox(0,0)[l]{\scriptsize $z$}}
\put(96,17){\circle*{2.8}}\put(98,21){\makebox(0,0)[l]{\scriptsize $y$}}
\put(125,37){\color{red}\circle*{4.5}}\put(129,37){\makebox(0,0)[l]{\scriptsize $p$}}
\put(125,17){\circle*{2.8}}\put(129,17){\makebox(0,0)[l]{\scriptsize $q$}}
\put(72,2){\makebox(0,0){\small (c) $G_2$}}
\end{picture}
\caption{The graph \(G\) and the two induced subgraphs \(G_1=G[X\cup\{r\}]\) and \(G_2=G[X\cup\{z,y,q\}]\), where \(X=N_G(v)\cup\{v\}\) is shown in red. The thick edges form a tree \(3\)-spanner of the corresponding graph.}
\label{fig:counterexample}
\end{figure}

\medskip
\noindent\textbf{The counterexample and its tree \(3\)-spanners.}
Let \(G\) be the graph shown in Figure~\ref{fig:counterexample}(a) and let \(X=N_G(v)\cup\{v\}=\{v,w,x,p,s\}\). In the argument of Lin and Lin~\cite[p.~4]{lin2025}, Lemma~4.3 needs to hold only for \(2\)-connected graphs. The graph \(G\) is \(2\)-connected since it contains the Hamiltonian cycle \(v\text{-}x\text{-}s\text{-}r\text{-}w\text{-}z\text{-}y\text{-}q\text{-}p\text{-}v\). The graph \(G-X\) has exactly two connected components, namely the isolated vertex \(r\) and the path \(z\text{-}y\text{-}q\). Thus, \(G_1=G[X\cup\{r\}]\) and \(G_2=G[X\cup\{z,y,q\}]\). 

Figure~\ref{fig:counterexample} shows that \(G\), \(G_1\), and \(G_2\) all admit tree \(3\)-spanners. Indeed, it is straightforward to verify that the endpoints of each non-tree edge are at distance at most three in the corresponding spanning tree formed by the thick edges.

To disprove \cref{stmt:counter}, we show that \(T_1[X]\ne T_2[X]\) for every pair of tree \(3\)-spanners \(T_1\) and \(T_2\) of \(G_1\) and \(G_2\), respectively. Since both neighbors of \(p\) in \(G_1\) lie in \(X\), \(p\) cannot be isolated in \(T_1[X]\). It therefore suffices to show that \(p\) is isolated in \(T_2[X]\). We establish this in the following two lemmas.

\begin{lemma}\label{lem:four-cycles}
Every tree \(3\)-spanner of \(G_2\) contains exactly three edges of the \(4\)-cycle \(C=w\text{-}x\text{-}y\text{-}z\text{-}w\) and exactly three edges of the \(4\)-cycle \(C'=p\text{-}q\text{-}y\text{-}z\text{-}p\).
\end{lemma}

\begin{proof}
Let \(T_2\) be a tree \(3\)-spanner of \(G_2\). In \(G_2\), \(C\) is the only cycle of length at most four containing \(\uedge{x}{y}\), and \(C'\) is the only cycle of length at most four containing \(\uedge{y}{q}\). We give the argument for \(C\), as the same argument applies to \(C'\).

First, suppose that \(\uedge{x}{y}\notin E(T_2)\). Since \(T_2\) is a tree \(3\)-spanner, the path from \(x\) to \(y\) in \(T_2\) has length at most three. Together with \(\uedge{x}{y}\), this path forms a cycle of length at most four, which must be \(C\). Thus \(T_2\) contains exactly three edges of \(C\).

Now suppose that \(\uedge{x}{y}\in E(T_2)\). Consider the paths in \(T_2\) from \(x\) to \(w\), from \(w\) to \(z\), and from \(z\) to \(y\). At least one of these paths must contain \(\uedge{x}{y}\), since otherwise \(T_2\) would contain another path from \(x\) to \(y\). Let \(P\) be such a path. Since its endpoints are adjacent in \(G_2\), \(P\) has length at most three. Together with the edge joining its endpoints, \(P\) forms a cycle of length at most four containing \(\uedge{x}{y}\), which must be \(C\). Thus \(T_2\) contains exactly three edges of \(C\).
\end{proof}

The only neighbors of \(p\) in \(X\) are \(w\) and \(v\). We now use \cref{lem:four-cycles} to show that no tree \(3\)-spanner of \(G_2\) contains either \(\uedge{w}{p}\) or \(\uedge{v}{p}\).

\begin{lemma}\label{lem:isolated}
For every tree \(3\)-spanner \(T_2\) of \(G_2\), the vertex \(p\) is isolated in \(T_2[X]\).
\end{lemma}

\begin{proof}
By \cref{lem:four-cycles}, \(T_2\) contains a three-edge path in \(C\) and another in \(C'\). These two paths share \(y\) and \(z\) and together form a subtree of \(T_2\) spanning \(G_2-\{v,s\}\). Thus \(\uedge{w}{p}\notin E(T_2)\), since adding it would create a cycle.

Since \(p\) and \(x\) are at distance three in the union of \(C\) and \(C'\), their distance in this subtree is at least three. If \(\uedge{v}{p}\in E(T_2)\), then \(d_{T_2}(v,x)=1+d_{T_2}(p,x)\ge 4\), contradicting \(\uedge{v}{x}\in E(G_2)\) and the fact that \(T_2\) is a tree \(3\)-spanner of \(G_2\). Thus \(p\) is isolated in \(T_2[X]\).
\end{proof}

It follows that \(T_1[X]\ne T_2[X]\). Since \(G\) admits a tree \(3\)-spanner, this disproves \cref{stmt:counter} and hence the forward implication of Lemma~4.3 of~\cite{lin2025}.

\section*{AI Disclosure}

ChatGPT proposed the NP-hardness proof and the counterexample to Lemma 4.3 of Lin and Lin. We reviewed both arguments and prepared the exposition presented here. We take full responsibility for the contents of this manuscript.

\bibliographystyle{plain}
\bibliography{ref}

\begin{thebibliography}{10}

\bibitem{AlthoferDDJS93}
Ingo Alth{\"{o}}fer, Gautam Das, David~P. Dobkin, Deborah Joseph, and
  Jos{\'{e}} Soares.
\newblock On sparse spanners of weighted graphs.
\newblock {\em Discret. Comput. Geom.}, 9:81--100, 1993.

\bibitem{Awerbuch85}
Baruch Awerbuch.
\newblock Complexity of network synchronization.
\newblock {\em J. ACM}, 32(4):804--823, 1985.

\bibitem{Brandstadt04}
Andreas Brandst{\"{a}}dt, Feodor~F. Dragan, Ho{\`{a}}ng-Oanh Le, and Van~Bang
  Le.
\newblock Tree spanners on chordal graphs: complexity and algorithms.
\newblock {\em Theor. Comput. Sci.}, 310(1-3):329--354, 2004.

\bibitem{Cai95}
Leizhen Cai and Derek~G. Corneil.
\newblock Tree spanners.
\newblock {\em {SIAM} J. Discret. Math.}, 8(3):359--387, 1995.

\bibitem{Couto25}
Fernanda Couto, Lu{\'{\i}}s Cunha, Edmundo Pinto, and Daniel Posner.
\newblock Minimizing distances between vertices and edges through tree
  {$t$}-spanners.
\newblock {\em Theor. Comput. Sci.}, 1048:115362, 2025.

\bibitem{Couto26}
Fernanda Couto, Lu{\'{\i}}s Cunha, and Daniel Posner.
\newblock Tree {$t$}-spanners for edge adjacency distances.
\newblock {\em Discret. Appl. Math.}, 389:34--45, 2026.

\bibitem{Couto20}
Fernanda Couto and Lu{\'{\i}}s Felipe~I. Cunha.
\newblock Hardness and efficiency on minimizing maximum distances in spanning
  trees.
\newblock {\em Theor. Comput. Sci.}, 838:168--179, 2020.

\bibitem{DeBerg26}
Sarita de~Berg, Jacobus Conradi, Peter Kramer, Andr{\'{e}} Nusser, and Sampson
  Wong.
\newblock A sublinear approximation algorithm for minimum dilation trees in the
  plane.
\newblock {\em CoRR}, abs/2609.08990, 2026.

\bibitem{lin2025}
Lan Lin and Yixun Lin.
\newblock On the characterization of graphs with tree 3-spanners, 2025.

\bibitem{PandaDas09}
B.~S. Panda and Anita Das.
\newblock Tree 3-spanners in 2-sep directed path graphs: Characterization,
  recognition, and construction.
\newblock {\em Discret. Appl. Math.}, 157(9):2153--2169, 2009.

\bibitem{Papadimitriou94}
Christos~H. Papadimitriou.
\newblock {\em Computational complexity}.
\newblock Addison-Wesley, 1994.

\bibitem{Papoutsakis14}
Ioannis Papoutsakis.
\newblock Tree 3-spanners of diameter at most 5.
\newblock {\em CoRR}, abs/1402.3573, 2014.

\bibitem{Papoutsakis18}
Ioannis Papoutsakis.
\newblock Tree spanners of bounded degree graphs.
\newblock {\em Discret. Appl. Math.}, 236:395--407, 2018.

\bibitem{PelegS89}
David Peleg and Alejandro~A. Sch{\"a}ffer.
\newblock Graph spanners.
\newblock {\em J. Graph Theory}, 13(1):99--116, 1989.

\end{thebibliography}
\end{document}